\documentclass[11pt,a4paper]{article}
\usepackage[margin=29mm]{geometry}
\usepackage{amsmath,amssymb,amsthm,microtype}
\usepackage{cite}
\usepackage[colorlinks=true,allcolors=black]{hyperref}
\newtheorem{theorem}{Theorem}
\newtheorem{lemma}[theorem]{Lemma}
\newtheorem{prop}[theorem]{Proposition}
\newcommand{\supp}{\operatorname{supp}}
\newcommand{\rk}{\operatorname{rank}}

\newcommand{\id}{\mathrm{id}}
\usepackage{booktabs,array}
\usepackage{tikz}
\usetikzlibrary{arrows.meta}
\newtheorem{cor}[theorem]{Corollary}
\newcommand{\ceil}[1]{\left\lceil #1\right\rceil}
\newcommand{\DepthOpt}{\mathcal D}

\title{How little wiring makes direct products universal?}
\hypersetup{pdfauthor={Niccolò Castronuovo, Alberto Dennunzio, Luciano Margara},
  pdftitle={How little wiring makes direct products universal?}}
\author{Niccolò Castronuovo$^{1}$ \quad Alberto Dennunzio$^{2}$ \quad Luciano Margara$^{1,*}$\\[6pt]
\small $^{1}$Department of Computer Science and Engineering, University of Bologna, Cesena, Italy\\
\small $^{2}$Department of Informatics, Systems and Communication,\\[-2pt]
\small University of Milano-Bicocca, Milan, Italy\\[3pt]
\small $^{*}$Corresponding author: \href{mailto:luciano.margara@unibo.it}{\texttt{luciano.margara@unibo.it}}}
\date{}
\begin{document}
\maketitle
\vspace{-2em}
\begin{abstract}
How much interaction between independent finite dynamical systems suffices to realize every transformation of $n$ labelled states? Each layer runs $d$ systems of $m$ states in parallel. Its transition matrix is the Kronecker product of their transition matrices. Between successive layers, a fixed permutation $P$ of the $m^d$ joint states, the only wiring in the model, can mix the coordinates. The factors may vary from layer to layer, while $P$ and the encoding are fixed before the target is given. For $d\ge2$ and $m\ge3$, a universal architecture exists if and only if $n\le m^d-m^{d-1}+1$. A single transposition suffices as the interconnection, at depth linear in $n$. On the smallest admissible grid, for fixed $d$ and at most $B$ points moved by $P$, the optimal worst-case number of layers is $\Theta_d(\max\{n^{1-1/d},n/B\})$, uniformly over $B\ge2$. An involution attains this order. The two matching lower bounds, one from counting the available programs and one from the sparsity of $P$, already hold with high probability for a uniformly random permutation target. Over a constant alphabet the trade-off disappears: on nearly full grids the depth is linear in $n$ for every support budget, uniformly in $d$, so a single transposition is optimal up to a constant factor.
\end{abstract}
\begin{small}

\end{small}

\section{Introduction}

A \emph{finite dynamical system} is a finite set $S$ together with a map $T:S\to S$; the dynamics is what one sees on iterating $T$. Nothing else is assumed: $T$ need not be invertible, and the set carries no structure beyond its labels.

A particularly economical way to build a large system is to run several small ones side by side. Keep $d$ registers, let each hold a symbol from an alphabet $X$ of size $m$, and update every register by a rule that reads only that register. The state space is the grid $X^d$ of all $d$-tuples, of size $m^d$, and the map is
\[
 (x_1,\ldots,x_d)\longmapsto\bigl(f_1(x_1),\ldots,f_d(x_d)\bigr).
\]
This is the \emph{direct product} of the $d$ one-register systems. It is cheap in two senses: describing it costs $d$ tables of $m$ entries instead of one table of $m^d$ entries, and the registers never communicate.

The price is a severe constraint on the dynamics. For example, a cycle of length $m^2$ cannot be a direct product of two systems with $m>1$ states each. Each coordinate of a point moving along the cycle is itself periodic, with period at most $m$ because there are only $m$ symbols, and the length of the cycle is the least common multiple of those two periods, which for $m>1$ is strictly less than $m^2$.

A small amount of communication already removes this particular obstruction. Number the rows and columns of an $m\times m$ array from zero. Advance the column index modulo $m$, then advance the row index only in column zero. The first map is a direct product. The second is a permutation moving just $m$ of the $m^2$ points. Together they traverse the array in a single cycle. Could an interconnection of the same order of magnitude serve \emph{every} transformation of the array, if we were allowed to reuse it?

We make the question precise as follows. Each \emph{layer} is a direct product. Each register reads only its own value at the entrance to that layer. Between successive layers the same permutation $P$ acts on the entire tuple. This \emph{interconnection}, the fixed wiring shared by every layer, can make the input to one register depend on several outputs of the preceding layer. A \emph{program} is such an alternating word, and its \emph{depth} is the number of layers it contains. To realize a system $T$ on $n$ states we also fix an injection $e$ storing each state at a grid point, and ask the whole word to send $e(x)$ to $e(T(x))$ for every state $x$. Only the end of the word has to be correct; intermediate configurations may wander outside the stored region, and the grid holds no clock or scratch counter. The two resources we measure are the depth and the size of the \emph{support} of $P$, that is, the number of grid points that $P$ moves. This measure has a direct interpretation for permutation targets. Distinct inputs must remain distinct throughout the computation, so a wiring that moves $\sigma$ points can affect at most $\sigma$ input trajectories at each use. The support size measures this limit on interaction, irrespective of how briefly $P$ can be described.

Two qualifications are needed before the question has content. First, we must specify what is fixed before the target is given. A free choice of encoding could absorb a relabelling of the target. An unrestricted target-dependent interconnection could itself store any permutation target. We therefore fix both $P$ and $e$ in advance, and only then are handed $T$. Second, some spare space is unavoidable. A layer that is not injective loses a whole row's worth of points at once, since it is a product and one of its factors must already be noninjective; so no layer has rank exactly $m^2-1$ on a square, and a map that merges just one pair of points cannot be realized on a fully occupied square.

We work at the limit imposed by this rank obstruction. On an $m\times m$ grid it permits $m(m-1)+1$ stored points, leaving only $m-1$ spare, one short of an empty column. We show that this missing point costs nothing in the order of the depth, for every support budget.

Theorem~\ref{cap} determines exactly how much space is needed: for $d\ge2$ and $m\ge3$, there exists a fixed architecture on a grid of $d$ equal sides of length $m$ that realizes every transformation of a set of $n$ states if and only if $n\le m^d-m^{d-1}+1$, and Proposition~\ref{onetransposition} shows that at that capacity one transposition already suffices as the interconnection, though at depth linear in $n$. Theorem~\ref{main} determines the optimal depth on the smallest admissible grid, up to constant factors: for fixed $d\ge2$ and support at most $B$, the least worst-case depth is $\Theta_d(\max\{n^{1-1/d},n/B\})$, uniformly over $B\ge2$, and a single involution attains it. For squares, the optimal depth decreases as $n/B$ while $B$ grows to order $\sqrt n$ and then remains of order $\sqrt n$, so a larger support does not improve the order of the depth. The trade-off requires a growing alphabet. Theorem~\ref{constant} shows that over a constant alphabet of at least three symbols, on nearly full grids, the depth is linear in $n$ for every support budget and uniformly in $d$; the single transposition of Proposition~\ref{onetransposition} is then optimal up to a factor $18m$.

Transposition of a full $M\times M$ array illustrates the obstruction imposed by sparse support. With the natural coordinate encoding, a fixed exchange of two points must be used at least $M(M-1)/2$ times to transpose the array, even if the layers in between are allowed to be noninjective (Corollary~\ref{rotation}). Counting the available programs gives a different obstruction, which survives when the support restriction is removed altogether. Both arguments apply already to targets that are permutations, where nothing is merged and the rank obstruction is silent.

The two cases of the upper bound use space differently. A permutation must preserve every distinction between inputs. To handle it we build reversible operations whose unwanted effects cancel on the entire grid, even on occupied points. For a singular target we may choose two inputs with equal destination. We place one in column one and the other in column two of the same row, and arrange that no other input lies in column one. A global column identification then frees column one. We use it repeatedly to protect selected entries from further identifications. Sorting by destination leaves only a small number of identifications across row boundaries.

Table~\ref{tab:models} compares the choices available to a program in several related models. In direct product decomposition~\cite{cmm} one may relabel the input graph to expose its factors, and the multiplicative structure of finite dynamical systems under the direct product is studied in~\cite{ng}. Here the encoding is fixed, and without wiring any sequence of layers collapses to one product by the mixed-product identity.

The closest parallel is with iterated networks. Chamberlain and Fiduccia~\cite{cf} generalize shuffle-exchange networks~\cite{wf} to arbitrary repeated wiring and characterize universality for permutation routing by primitivity of an associated digraph. Their switches can act independently. Here a unary permutation makes the same choice on every parallel line. A shuffle of a single line, elementary in a Rubik table~\cite{sy}, must therefore be synthesized. Lemmas~\ref{parity} and~\ref{line} show how to isolate one line while restoring every other point. Token passing networks~\cite{alr} also fix a directed graph before the input is known: tokens enter one at a time, move along arcs into empty vertices and leave in some order. Their permutational power is limited, since for each bound on the number of tokens present at once only finitely many classes of output permutations arise. Here every point moves at every layer, every transformation is realized, and the question is how often the fixed wiring must be used.

In memoryless computation the classical $2d-1$ bound for bijections is related to rearrangeability of butterfly networks~\cite{bgt,gr}. Alon, Chung and Graham~\cite{acg} route permutations on a fixed graph by matchings, each step exchanging the tokens at the two ends of every edge of a matching, and use the same argument to bound the number of steps on a Cartesian product of graphs. We recall it in Lemma~\ref{routing}, where a round permutes all lines of one direction. General transformations admit $4d-3$ instructions~\cite{gr}, but the rank obstruction prevents us from implementing arbitrary singular instructions on the full grid. We therefore separate reversible routing from identifications. The group of invertible layers is $\mathrm{Sym}(X)^d$. Even permuting the registers costs us interconnections, whereas the larger group of unary permutations in~\cite{cfg} includes register permutations.

In complete simulation~\cite{bcg} the update rules are fixed and the program selects registers; in that model no $n$-complete transformation updates all registers in parallel, whereas a sequentially $n$-complete transformation can update all but one register in parallel. Here every layer updates all registers in parallel, the program chooses the unary maps, and the same $P$ acts between consecutive layers. This also distinguishes our resource measure from gate arity in reversible computation~\cite{bks}. A gate on just two registers can move a positive fraction of the grid. For permutation targets, the support of $P$ bounds the number of trajectories affected at each use (Lemma~\ref{delete}).

The paper is organized as follows. Section~\ref{model} defines the model and states the results. Section~\ref{small} proves the capacity theorem and determines the minimum support. Section~\ref{construction} builds reversible operations on a full grid, and Section~\ref{compile} uses an empty slice to realize every target at capacity. Section~\ref{lower} proves the lower bounds, Section~\ref{constsec} treats constant alphabets, and Section~\ref{limits} discusses consequences and limitations.

\clearpage
\begin{table}[!t]
\centering
\caption{Related models, their building blocks and the questions they address.}
\label{tab:models}
\medskip
\small
\setlength{\tabcolsep}{5pt}
\begin{tabular}{@{}>{\raggedright\arraybackslash}p{.285\linewidth}>{\raggedright\arraybackslash}p{.365\linewidth}>{\raggedright\arraybackslash}p{\dimexpr.35\linewidth-4\tabcolsep\relax}@{}}
\toprule
\textbf{Model} & \textbf{Operation or factors} & \textbf{Main question} \\
\midrule
Iterated networks~\cite{cf,wf} &
Independent switches between copies of fixed wiring &
Can the network route every permutation? \\
\addlinespace
Token passing networks~\cite{alr} &
Move tokens one at a time along the arcs of a fixed digraph &
Which permutations can the network produce? \\
\addlinespace
Memoryless computation~\cite{bgt,gr} &
Update one register using all registers &
How many instructions suffice? \\
\addlinespace
Permutation groups~\cite{cfg} &
Update one register by a permutation in a given group &
When do these updates generate the whole group? \\
\addlinespace
Complete simulation~\cite{bcg} &
Choose one register and apply its fixed update rule &
Can one network simulate all transformations? \\
\addlinespace
Rubik tables~\cite{sy} &
Permute a single row or column arbitrarily &
How many shuffles suffice to rearrange the table? \\
\addlinespace
Routing via matchings~\cite{acg} &
Exchange the tokens at the ends of a matching of a fixed graph &
How many matchings route every permutation? \\
\addlinespace
Reversible gates~\cite{bks} &
Apply a gate to selected registers &
Which gates suffice for reversible universality? \\
\addlinespace
Direct product decomposition~\cite{cmm} &
Graph factors whose product is isomorphic to the input &
How can the factors of a given graph be recovered? \\
\midrule
\textbf{This work} &
Parallel unary maps separated by the same permutation $P$ &
What depth is optimal at minimum size for a given support budget? \\
\bottomrule
\end{tabular}
\end{table}

\section{Model and results}\label{model}

Write $[k]=\{1,\ldots,k\}$ for every positive integer $k$. A finite dynamical system on $[n]$ is a map $T:[n]\to[n]$. Let $X$ be a set of $m$ symbols. A \emph{layer} on $X^d$ is any map of the form
\[
 K(x_1,\ldots,x_d)=(f_1(x_1),\ldots,f_d(x_d)),\qquad f_a:X\to X.
\]
Write $\mathcal K$ for the monoid of layers. For a permutation $P$ of $X^d$, a program of depth $\ell\ge1$ has the form
\begin{equation}\label{program}
 H=K_\ell P K_{\ell-1}\cdots P K_1,\qquad K_i\in\mathcal K.
\end{equation}
Maps act from right to left. We often describe words with consecutive layers or with $P$ at either end. Adjacent layers compose to a layer, and identity layers can be inserted wherever needed. Thus a word using $P$ exactly $s$ times gives a program of depth $s+1$.

An architecture consists of $P$ and an injection $e:[n]\to X^d$. We require
\begin{equation}\label{embed}
 H e=eT.
\end{equation}
Use a unit column for each input and identify maps with their matrices in lexicographic order. Write $F_{i,a}$ for the transition matrix of $f_{i,a}$, the system running in register $a$ during layer $i$. For $d=2$,
\[
 K_i=F_{i,1}\otimes F_{i,2},\qquad
 H=(F_{\ell,1}\otimes F_{\ell,2})P\cdots P(F_{1,1}\otimes F_{1,2}).
\]
Here $\otimes$ combines the two simultaneous updates, while ordinary matrix multiplication composes successive operations. In general $K_i=\bigotimes_{a=1}^d F_{i,a}$. Equation~\eqref{embed} reads $H E=E A$ for the injection matrix $E$ and the target matrix $A$. In particular $H^t e=eT^t$ for all $t\ge0$. Only the entire word has to implement a transition, so intermediate states may leave the encoded set.

\begin{figure}[htbp]
\centering
\begin{tikzpicture}[x=1cm,y=1cm,>=Latex,
   wire/.style={->,line width=.5pt},unit/.style={draw=blue!45!black,fill=blue!5,
   minimum width=1.35cm,minimum height=.61cm,rounded corners=1.5pt},
   mix/.style={draw=black!75,fill=black!9,minimum width=.75cm,
   minimum height=3.1cm,rounded corners=2pt}]
\foreach \x/\i in {0/1,3.8/2,9.3/\ell}{
  \draw[rounded corners=3pt,black!55,dashed] (\x-.88,-1.56) rectangle (\x+.88,1.56);
  \node at (\x,1.92) {$K_{\i}$};
  \foreach \y/\a in {1.13/1,.32/2,-1.13/d}{
   \node[unit] at (\x,\y) {$f_{\i,\a}$};}
  \node at (\x,-.35) {$\vdots$};
}
\foreach \x in {1.9,5.7,7.4}{\node[mix] at (\x,0) {$P$};}
\foreach \y in {1.13,.32,-1.13}{
 \draw[wire] (-1.67,\y)--(-.69,\y);
 \draw[wire] (.69,\y)--(1.51,\y);
 \draw[wire] (2.29,\y)--(3.11,\y);
 \draw[wire] (4.49,\y)--(5.31,\y);
 \draw[wire] (7.79,\y)--(8.61,\y);
 \draw[wire] (9.99,\y)--(10.98,\y);
 \node at (6.55,\y) {$\cdots$};
}
\node at (-1.25,1.93) [anchor=east] {$e(x)$};
\node at (10.13,1.93) [anchor=west] {$e(T(x))$};
\end{tikzpicture}
\caption{One transition, read from left to right starting at $K_1$. Each dashed box is a parallel layer (for two registers, $F_{i,1}\otimes F_{i,2}$). The grey boxes all apply the same $P$ to the full tuple. Only these interconnections can transmit information between registers.}
\label{fig:word}
\end{figure}
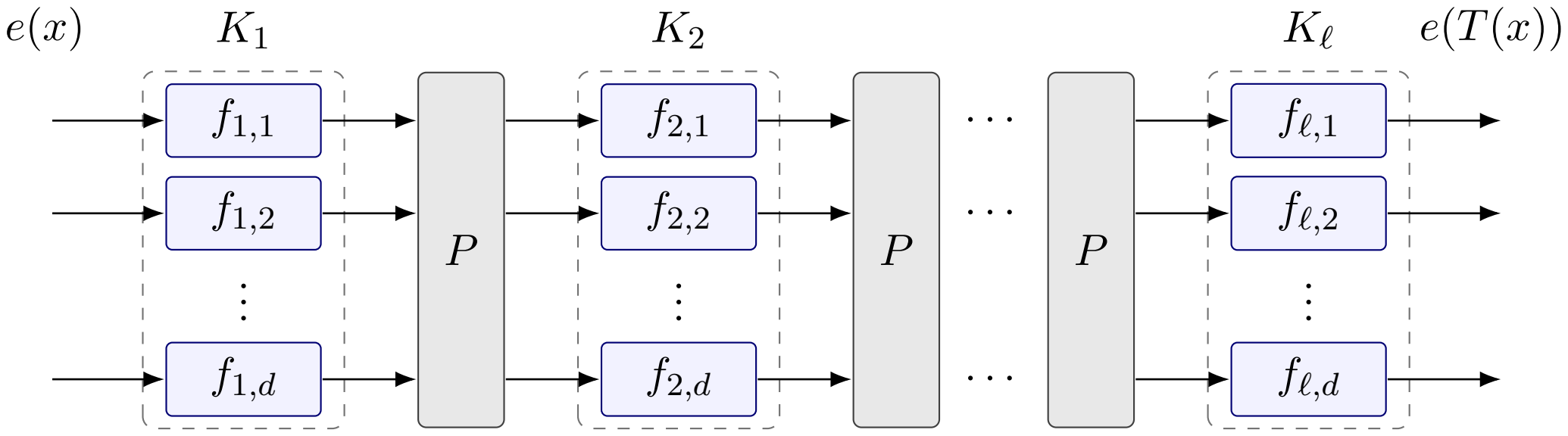

Figure~\ref{fig:word} shows how the two kinds of maps alternate. The layer index changes while $P$ remains fixed.

The support of $P$ is $\{x:P(x)\ne x\}$. For a budget $B$ let
\[
 \DepthOpt_d(n,m,B)=
 \min_{P,e:\,|\supp P|\le B}\ \max_{T:[n]\to[n]}\
 \min\{\ell:\text{a program of depth }\ell\text{ satisfies \eqref{embed}}\}.
\]
An empty minimum is infinite. The order of the extrema is important. Both $e$ and $P$ may depend on the parameters, but neither may depend on $T$. The cost counts layers rather than all letters of the word. Distinct actions outside $e([n])$ may realize the same target. Call an architecture \emph{universal} for $[n]$ if every transformation of $[n]$ is realized by some program built from that $P$ and that $e$, at whatever depth; the minimum above is finite precisely when some architecture of support at most $B$ is universal.

\begin{theorem}[Optimal depth at minimum side]\label{main}
Let $n,d\ge2$ and set
\begin{equation}\label{size}
 m_*=\min\{k\ge3:n\le(k-1)k^{d-1}+1\}.
\end{equation}
Among grids of equal sides at least three, $m_*$ is the smallest side allowing universality. For fixed $d$, uniformly over integers $B\ge2$,
\[
 \DepthOpt_d(n,m_*,B)=\Theta_d\!\left(\max\left\{n^{1-1/d},\frac nB\right\}\right).
\]
The upper bound uses a single involution and the same encoding for every budget. The involution may depend on $B$. The lower bound holds for every $m=\Theta_d(n^{1/d})$, with constants also depending on the comparison constants.
\end{theorem}

We have $n^{1/d}\le m_*\le\ceil{n^{1/d}}+1$. For the upper estimate put $k=\ceil{n^{1/d}}+1$ in~\eqref{size}. Thus $m_*^d=n+O_d(n^{1-1/d})$. Budgets zero and one force $P=\id$. In that case universality is possible exactly when $n\le m_*$, by Proposition~\ref{onetransposition}.

\begin{cor}[Threshold support]\label{explicit}
At side $m_*$ an involution moving at most $2dm_*$ points suffices for depth $O_d(n^{1-1/d})$. Every universal architecture of this side achieving that depth must move $\Omega_d(n^{1/d})$ points.
\end{cor}

\begin{table}[htbp]
\centering
\begin{tabular}{@{}rrrrr@{}}
\toprule
$n$ & minimum side $m_*$ & spare points & budget $2dm_*$ & points moved\\
\midrule
$10^{4}$ & $101$ & $201$ & $404$ & $210$\\
$10^{6}$ & $1\,001$ & $2\,001$ & $4\,004$ & $2\,274$\\
$10^{8}$ & $10\,001$ & $20\,001$ & $40\,004$ & $22\,834$\\
\bottomrule
\end{tabular}
\caption{Two factors, so $2dm_*=4m_*$. The fourth column is a budget sufficient for the optimal order of depth, by Corollary~\ref{explicit}; the fifth is the support $8dr+2$ of the involution that Section~\ref{compile} then selects, which lies between one half and three fifths of the budget in these three examples. The spare points are $m_*^d-n$. All of these concern worst-case asymptotics, not the shortest program for a particular input.}
\label{tab:sizes}
\end{table}

We first separate the exact space obstruction from the depth question.

\begin{theorem}[Capacity]\label{cap}
For $d\ge2$ and $m\ge3$, some fixed architecture on $X^d$ realizes every transformation of $[n]$ if and only if
\[
                 n\le m^d-m^{d-1}+1.
\]
\end{theorem}
\begin{prop}[Smallest support]\label{onetransposition}
Let $d\ge2$, $m\ge3$ and $1\le n\le (m-1)m^{d-1}+1$. The minimum support of a universal interconnection is zero if $n\le m$ and two if $n>m$. In either case a single transposition suffices for depth at most $9(n-1)+1$.
\end{prop}
We prove both statements together. Theorem~\ref{main} shows that the support matters when the alphabet grows. Over a constant alphabet it does not.
\begin{theorem}[Constant alphabets]\label{constant}
Let $m\ge3$, $d\ge2$ and $m^{d-1}<n\le(m-1)m^{d-1}+1$. For every $B\ge2$, including $B\ge m^d$,
\[
 \frac{n}{2m}-1\ \le\ \DepthOpt_d(n,m,B)\ \le\ 9n-8 .
\]
In particular, for fixed $m$, $\DepthOpt_d(n,m,B)=\Theta_m(n)$ uniformly in $d$ and $B\ge2$.
\end{theorem}

\section{Capacity and minimum support}\label{small}

\begin{proof}[Proof of Theorem~\ref{cap} and Proposition~\ref{onetransposition}]
The argument below is a quantitative version of the classical fact that the symmetric group together with a map of rank one less than the size of its domain generates the full transformation monoid (see, for example, the proof of Theorem~1 in~\cite{gr}). The issue here is that no layer on $X^d$ has rank $m^d-1$. We exhibit a subset on which a layer has precisely the required defect, and give the word length explicitly.

For necessity take a target of rank $n-1$, where rank means image size and $n\ge2$. A word consisting entirely of permutations cannot identify two encoded points. A nonbijective layer has rank at most $(m-1)m^{d-1}$, since the rank of a product is the product of the ranks of its factors. The rank of the word is bounded by the rank of that layer and is at least $n-1$ by~\eqref{embed}. This proves necessity even for a target-dependent encoding. The case $n=1$ is immediate. Assume $n\ge2$ in the rest of the proof and identify $X$ with $[m]$.

First consider $P=\id$. If $n\le m$, encode the states on one line and update only its varying coordinate. Conversely, when $P=\id$ every program reduces to a single layer. Write $e=(e_1,\ldots,e_d)$. If $e_i(x)=e_i(y)$ for distinct inputs, then $e_i(T(x))=e_i(T(y))$ for every realizable $T$. Universality lets us prescribe $T(x)$ and $T(y)$ arbitrarily, so $e_i$ is constant. Thus every $e_i$ is constant or injective. Since $e$ is injective, at least one coordinate is injective and $n\le m$. For $n>m$ the support must therefore be at least two, since no permutation moves exactly one point.

For sufficiency let $P$ exchange $(1,\ldots,1)$ and $(2,\ldots,2)$. Conjugation by a product of permutations gives the transposition of any two tuples differing in every coordinate. For arbitrary distinct $x,y$ choose $z_i\notin\{x_i,y_i\}$ for each $i$. Then
\[
            (x\ y)=(x\ z)(y\ z)(x\ z).
\]
Thus every transposition of grid points costs at most three uses of $P$, and fixes every other point at the end of the word.

Let $U$ be the slice $x_1=1$. Fix $p=(1,1,\ldots,1)$ and $q=(2,1,\ldots,1)$. Choose the encoded set $V$ inside $(X^d\setminus U)\cup\{p\}$, containing $p,q$ whenever $n\ge2$. The unary replacement $1\mapsto2$ in coordinate one now acts on $V$ as the elementary map sending $p$ to $q$ and fixing all other points. To send arbitrary $x\in V$ to $y\in V\setminus\{x\}$, conjugate this map by a permutation of $V$ carrying $(p,q)$ to $(x,y)$. Two transpositions suffice for that permutation, first placing $p$ and then placing the current image of $q$ without moving $x$.

For the depth bound we avoid undoing these permutations after every identification. Attach to each occupied position the common target of the inputs now there. Initially each position represents a single input. A swap transports these labels and a collapse is performed only on positions of equal label. This maintains the common-target invariant. At each step choose two occupied positions whose original inputs have the same target, move them to $p,q$ by at most two swaps within $V$, and apply the collapse. No other occupied position is affected by the collapse. This costs at most six uses of $P$ per identification. After $n-\rk T$ identifications, each occupied position has a distinct prescribed destination in $V$. Extend that assignment to a permutation of $V$, which takes at most $n-1$ swaps by cycle decomposition. The total is at most $6(n-\rk T)+3(n-1)$ uses of $P$.
\end{proof}

Fix for the rest of the upper bound $m=m_*$ and $X=[m]$. Use the encoding just constructed, in a fixed order starting with $p,q$ and then taking the remaining points outside $U$ lexicographically. At capacity there are exactly $m^{d-1}-1$ unused positions, all in $U$. The following reversible operations require no empty positions.

\section{Reversible operations on a full grid}\label{construction}

\subsection{The involution}

Throughout the construction $r$ is a positive integer satisfying $7r+6\le m$. Reserve distinct \emph{names}, that is, distinct symbols of the alphabet $X$, as follows:
\[
 \underbrace{o,u,v,w}_{4},\quad
 \underbrace{\alpha_i,\beta_i\ (1\le i\le2r+1)}_{4r+2},\quad
 \underbrace{\theta_i\ (1\le i\le2r)}_{2r},\quad
 \underbrace{\zeta_i\ (1\le i\le r)}_{r}.
\]
All these symbols may occur in occupied positions. A \emph{direction} is a coordinate index $a\in[d]$. For each direction $a$, let $b$ be its cyclic successor, that is, $b=a+1$ for $a<d$ and $b=1$ for $a=d$. In the plane whose other coordinates equal $o$, use the notation $(x_a',x_b')$ for the two varying entries. Define $P$ by the following transpositions, fixing everything else:
\begin{align}
 (\alpha_i,u)&\longleftrightarrow(\beta_i,u) &&1\le i\le 2r+\mathbf{1}_{a=1},\label{matches}\\
 (v,\theta_i)&\longleftrightarrow(w,\theta_i) &&1\le i\le2r.\label{masks}
\end{align}
Every endpoint has precisely two entries different from $o$. Their symbol classes determine the direction and the family, including when $d=2$. All pairs are disjoint. Thus
\begin{equation}\label{support}
 P^2=\id,\qquad |\supp P|=8dr+2.
\end{equation}
The extra pair in direction one makes $P$ odd. This matters when $m$ is even, since every product of unary permutations is then even on the grid.

\subsection{Cancellation on occupied points}

A line in direction $a$ is obtained by fixing all coordinates except $a$. A plane in directions $a,b$ is defined similarly, with rows indexed by $x_b'$. All costs below count uses of $P$. Conjugating an entire word by a product of unary permutations has zero additional cost.

\begin{lemma}[Two batches]\label{batch}
Let $r\ge1$ and $7r+6\le m$, let $a$ be a direction and let $b$ be its cyclic successor. Each of the following permutations costs at most two uses of $P$ and fixes every point outside the specified cycles:
\begin{enumerate}
\item up to $r$ disjoint $3$-cycles on any one line in direction $a$,
\item the same exchange of two values in direction $a$ on any even set of at most $2r$ rows of a single $(a,b)$ plane.
\end{enumerate}
\end{lemma}
\begin{proof}
For $1\le k\le r$ let $S$ exchange $\alpha_i$ with $\zeta_i$ for $i\le k$ in coordinate $a$ only. The only endpoints of $P$ moved by $S$ are the selected $\alpha_i$ endpoints in~\eqref{matches}. In that coordinate the other families use $u,v,w,\theta_j$ or $o$, and no endpoint uses any $\zeta_i$. In $(SPS^{-1})P$ all unchanged pairs cancel, and each selected pair contributes $(\zeta_i\ \beta_i)(\alpha_i\ \beta_i)=(\alpha_i\ \zeta_i\ \beta_i)$ on its line. Products of unary permutations can move that line to any parallel line and rename these disjoint triples in any prescribed order.

For the second operation exchange $\theta_i$ with $\zeta_i$ in coordinate $b$ for $i\le k$. The cyclic successor rule gives a unique direction controlled by $b$. Only its selected pairs in~\eqref{masks} change. The product $(SPS^{-1})P$ now exchanges $v,w$ in the $2k$ rows indexed by $\theta_i,\zeta_i$ for $i\le k$. Rename the two values, the rows and the fixed plane indices as required. Empty batches cost nothing.
\end{proof}

\begin{lemma}[Parity and single exchanges]\label{parity}
Let $r\ge1$ and $7r+6\le m$. Put $c=6d+1$, $a_0=3c+8$, and $s_0=(2d-1)a_0$. A transposition within a line costs at most $a_0$. Any transposition of grid points costs at most $s_0$.
\end{lemma}
\begin{proof}
A matching of $2k\le2r$ edges on a line costs at most four uses. Group the edges in pairs and apply
\[
                  (i\ j)(k'\ l)=(i\ j\ k')(j\ k'\ l).
\]
Different pairs use disjoint symbols, so each of the two rounds of triples is a batch in Lemma~\ref{batch}. Cancel all but the first pair of~\eqref{matches} in direction one by multiplying $P$ by the remaining $2r$ edges in that direction, all $2r$ edges in each other direction, and every family~\eqref{masks}. Each direction costs four plus two uses, in addition to the initial $P$. The resulting single transposition costs $c$ and can be moved by conjugation to any line in direction one.

Let $x,y$ differ only in direction $a\ne1$. Choose $z$ differing from $x$ only in direction one. A $3$-cycle $C$ on the $a$-line of $x$ sending $x$ to $y$ fixes $z$. Therefore $(y\ z)=C(x\ z)C^{-1}$ costs at most $c+4$. Now
$(x\ y)=(y\ z)(x\ z)(y\ z)$ costs at most $3c+8$. Finally, join arbitrary endpoints by a path of $k\le d$ single-coordinate changes, changing each differing coordinate once. Apply its edge swaps forward, then backward omitting the last edge. This exchanges the endpoints and restores the interior, at cost at most $(2k-1)a_0$.
\end{proof}

\begin{lemma}[Lines and rows]\label{line}
Let $r\ge1$ and $7r+6\le m$, and let $b$ be the cyclic successor of $a$. An arbitrary permutation on one line costs at most $\Phi$, and exchanging two specified entries of coordinate $a$ on an arbitrary subset of rows of one $(a,b)$ plane costs at most $\Psi$, where
\[
 \Phi=8\ceil{m/(4r)}+2a_0,\qquad \Psi=2\ceil{m/(2r)}+a_0.
\]
\end{lemma}
\begin{proof}
Every permutation is a product of two matchings. On a cycle indexed by $\mathbb Z/k\mathbb Z$ use the reflections $i\mapsto-i$ and $i\mapsto1-i$, combining reflections on disjoint cycles. Remove one edge if a matching is odd and implement it by Lemma~\ref{parity}. Group the remaining edges in even batches of at most $2r$, each costing four as in that proof. There are at most $\ceil{m/(4r)}$ batches per matching. For the row selection remove one row if needed, implement its swap by Lemma~\ref{parity}, and partition the remaining rows into even batches of size at most $2r$. Apply Lemma~\ref{batch} to each batch.
\end{proof}

\begin{lemma}[Routing on the full grid]\label{routing}
Let $r\ge1$ and $7r+6\le m$. Every permutation of $X^d$ costs at most $R=(2d-1)m^{d-1}\Phi$.
\end{lemma}
\begin{proof}
We recall the reversible routing argument~\cite{acg,bgt,gr,sy}. A round permutes all lines parallel to one direction, independently. We prove by induction that $2d-1$ rounds suffice in a fixed order of directions. The induction runs over the number of coordinates of the abstract routing problem, which is one less at each step and need not be at least two; its base case is a single coordinate, where one round permutes the whole line and $2d-1=1$.

Make a bipartite multigraph whose two vertex classes are copies of the lines parallel to coordinate one. Each point gives an edge from its source line to its destination line. The graph is $m$-regular. Counting edges incident to a subset of the left vertices gives Hall's condition. Repeatedly removing a perfect matching colours the edges with $m$ colours, each occurring exactly once at each vertex. The first round sends each point to the position of its colour on its source line. Within each colour slice the desired destination lines now define a permutation of $X^{d-1}$. Route these in parallel in the same $2d-3$ directions by induction. A last round places every point at its destination on its destination line. Each round uses $m^{d-1}$ separate line permutations, each available by Lemma~\ref{line} in the original grid.
\end{proof}

\section{Using an empty slice at capacity}\label{compile}

\begin{prop}\label{instruction}
For $r\ge1$ with $7r+6\le m$, the fixed encoding of Section~\ref{small} and the involution~\eqref{support} realize every target at depth at most
\begin{equation}\label{upper}
 1+2R+2(m-2)m^{d-2}\Psi+2s_0 m^{d-1}.
\end{equation}
\end{prop}
\begin{proof}
If $T$ is bijective, extend its encoded action by the identity off the encoded set and use Lemma~\ref{routing}. Otherwise attach to each input its encoded destination as a label. Labels describe the synthesis of the word and are never stored in the grid.

\paragraph{Opening the slice}
Choose two inputs of equal label. Move them to $p,q$ by at most two swaps within the encoded set, tracking the second after moving the first. Since $p$ was the only encoded point of $U$, the replacement $1\mapsto2$ in coordinate one merges just this pair. This leaves $U$ empty. Sorting, each complete sweep step and each subsequent individual merge restore this condition, although their intermediate layers may use $U$. Each occupied position represents a set of inputs with one common label.

\paragraph{Sorting}
Order the lines parallel to coordinate one lexicographically by their remaining coordinates. List positions $2,\ldots,m$ of each line consecutively in that order. Sort the representatives by label into an initial segment of this list, with all vacancies at the end. There is room since $n-1\le(m-1)m^{d-1}$. This assignment of distinct positions extends to a permutation of the whole grid by matching the complements. Apply Lemma~\ref{routing}. The slice need only be empty at the end of this permutation.

\paragraph{Sweeping the lines}
For $j=2,\ldots,m-1$, protect the lines on which position $j$ is occupied and position $j+1$ is either empty or has a different label. Protection swaps $j$ with $1$ in coordinate one on exactly those lines. For each of the $m^{d-2}$ settings of coordinates $3,\ldots,d$, the selected lines are a set of rows in one $(1,2)$ plane. Implement their swaps by Lemma~\ref{line}. Apply the global unary replacement $j\mapsto j+1$ and undo protection.

At the start of step $j$ the prefix through $j$ has one representative at the right endpoint of each nonempty run of equal labels in the original sorted prefix. Positions to the right are unchanged, and position one is empty. If $j$ is empty, the replacement has no effect on that line. If the run continues, it merges the two equal labels. Otherwise the representative at $j$ returns from position one after the replacement. These cases prove the invariant inductively, including the partially filled last line. The complete sweep costs at most $2(m-2)m^{d-2}\Psi$.

\paragraph{Crossing line boundaries}
Each label formed one interval before the sweep. If it met $k$ lines, it has $k$ representatives left and crossed $k-1$ boundaries between consecutive lines. A boundary is crossed by at most one label. Consequently at most $m^{d-1}-1$ more identifications are needed in total.

For each such pair move its two representatives to $p,q$ by at most two swaps. First swap one with the empty $p$, then move the other to $q$ if needed. If $q$ contained a third representative, it moves to the second representative's former position outside $U$. Replace $1$ by $2$ in coordinate one. This restores the empty slice and merges only the intended pair. The boundary count was made before these moves and does not require the sorted order to persist. Including the opening step, all individual merges cost at most $2s_0m^{d-1}$.

Finally the surviving labels are distinct, so the prescribed placement again extends to a permutation of the grid. A second application of Lemma~\ref{routing} finishes the word. Combining consecutive layers proves~\eqref{upper}.
\end{proof}

\subsection{A sweep with unequal fibres}

For $m=5$ consider the following sorted labels in columns $2$ through $5$ after opening column one. A dash denotes an empty position. The example illustrates the sweep as a combinatorial operation. For this small side the swaps can be synthesized by Section~\ref{small}.
\[
\begin{pmatrix}
 A&A&B&B\\ B&C&C&D\\ D&D&D&D\\ D&E&F&F\\ G&G&-&-
\end{pmatrix}
\quad\longrightarrow\quad
\begin{pmatrix}
 -&A&-&B\\ B&-&C&D\\ -&-&-&D\\ D&E&-&F\\ -&G&-&-
\end{pmatrix}.
\]
At the first step rows two and four are protected. At the second step row five must be protected because its next entry is empty. Only $B$ and $D$ still need identifications after the sweep. They account for one and two boundaries respectively, so three individual merges suffice.

\subsection{Choosing the budget}

If $m<13$ or $B<8d+2$, use Proposition~\ref{onetransposition}, whose interconnection is a transposition and so fits any budget $B\ge2$. Its cost is at most $9(n-1)+1$. If $B<8d+2$ then $n/B>n/(8d+2)$, so this is $O_d(n/B)$. If $m<13$ then $n\le m^d<13^d$, and both the cost and the claimed estimate are bounded by constants depending only on $d$. In the remaining cases set
\[
 r=\min\left\{\left\lfloor\frac{m-6}{7}\right\rfloor,
                \left\lfloor\frac{B-2}{8d}\right\rfloor\right\}.
\]
Then $r\ge1$, $8dr+2\le B$, and $r=\Theta_d(\min\{m,B\})$. In particular $\Phi,\Psi=O_d(m/r)$. Equation~\eqref{upper} yields
\[
 O_d(m^d/r)=O_d\left(\max\{n^{1-1/d},n/B\}\right).
\]
The constants are independent of $B$. Choosing $B=2dm$ proves the upper bound of Corollary~\ref{explicit}.

\section{Why more depth is necessary}\label{lower}

The depth has two independent obstructions. One limits the amount of information the unary maps can specify. The other limits how many trajectories the interconnection can affect. Throughout this section the encoding and the permutation are arbitrary but fixed. Set $Q=m^{dm}$, the number of layers, and $\sigma=|\supp P|$.

\begin{prop}[Counting]\label{counting}
If every target has depth at most $s+1$, then
\[
                 s+1\ge\frac{n\log n-\log 2}{dm\log m}.
\]
For a uniform permutation target, the probability of depth at most $s+1$ is at most $2Q^{s+1}/n!$.
\end{prop}
\begin{proof}
Each unary map has $m^m$ choices. Different tuples of unary maps give different layers, as can be seen by projecting their outputs. There are at most $\sum_{j=1}^{s+1}Q^j\le2Q^{s+1}$ words of the allowed depths. Each word induces at most one target because $e$ is fixed and injective. Comparing with $n^n$ gives the first assertion. Counting only the $n!$ permutation targets gives the second.
\end{proof}

\begin{lemma}[Deleting the interconnection]\label{delete}
Suppose a program with $s$ uses of $P$ realizes a permutation $\pi$ of $[n]$. Some $G\in\mathcal K$ satisfies
\[
    |\{x\in[n]:Ge(x)=e(\pi(x))\}|\ge n-\sigma s .
\]
\end{lemma}
\begin{proof}
Track the $n$ encoded inputs throughout the word. At every intermediate time they occupy distinct positions. If two met, all subsequent maps would send them to the same output, contrary to injectivity of $e\pi$. Mark an input whenever its trajectory is moved by $P$. At most $\sigma$ inputs are marked at any particular occurrence, hence at most $\sigma s$ distinct inputs are marked in total.

Delete every occurrence of $P$ and compose the remaining layers to obtain $G$. On an unmarked input, the shortened computation agrees with the original after every corresponding layer. The deleted steps fixed its original trajectory, so by induction the two computations place it at the same position after every layer. This proves the claim without any assumption on what happens to marked inputs after deletion.
\end{proof}

\begin{prop}[Support bound]\label{random}
For $1\le t\le n$, a uniform permutation $\pi$ satisfies, with probability at least $1-Q/t!$, the following property. Every program realizing $\pi$ uses $P$ a number $s$ of times satisfying
\[
                              \sigma s\ge n-t+1 .
\]
\end{prop}
\begin{proof}
Fix $G\in\mathcal K$ and a set of $t$ inputs. If their images under $Ge$ are distinct and in $e([n])$, exactly $(n-t)!$ permutations agree with the prescription on those inputs. Otherwise none does. A union bound over the $\binom nt$ sets gives probability at most $1/t!$ of at least $t$ agreements with $G$. A second union bound over all layers shows that, outside an event of probability at most $Q/t!$, every layer has fewer than $t$ agreements. Apply Lemma~\ref{delete}.
\end{proof}

\begin{proof}[Completion of the proofs of Theorem~\ref{main} and Corollary~\ref{explicit}]
For fixed $d$ and $m=\Theta_d(n^{1/d})$, Proposition~\ref{counting} gives depth $\Omega_d(n^{1-1/d})$. Take $t=(d+2)m$, which is at most $n$ for sufficiently large $n$. Then
\[
 \log(Q/t!)=-2m\log m+O_d(m),
\]
by Stirling's formula. Proposition~\ref{random} therefore gives $\sigma s\ge n-O_d(m)$ for some target, and in fact for almost every permutation target. Since $\sigma\le B$, this gives the other term $\Omega_d(n/B)$. If $\sigma=0$, universality is impossible in this range. At depth $O_d(n^{1-1/d})$ the same inequality forces $\sigma=\Omega_d(n^{1/d})$.
\end{proof}

The two lower bounds also hold simultaneously for almost every permutation. To see this, take $s+1\le(1-\epsilon)\log(n!)/\log Q$ in Proposition~\ref{counting}, for fixed $0<\epsilon<1$. Its probability bound is at most $2/(n!)^\epsilon$. Together with Proposition~\ref{random} this gives the lower bound with high probability for every sequence of architectures fixed before the target is sampled, with $m=\Theta_d(n^{1/d})$ and $\sigma\le B$. A target that cannot be realized has infinite depth. The matching upper bound holds for the architectures constructed in Sections~\ref{small}--\ref{compile}. The exceptional set can depend on the architecture.

\subsection{An explicit hard permutation}

For the nearly full grids of Theorem~\ref{main} there is a direct witness to the support obstruction. It also explains why sparse interconnections have trouble moving information between coordinates. Put $V=e([n])$, $N=m^d$, and let $\Gamma$ rotate a tuple by one place, so that $(\Gamma x)_a=x_{a+1}$ with cyclic indexing. On $V\cap \Gamma^{-1}(V)$ prescribe $x\mapsto \Gamma x$. This partial injection extends to a permutation $\rho$ of $V$ by matching the remaining inputs and outputs in lexicographic order.

\begin{cor}\label{rotation}
Every program for $e^{-1}\rho e$ with $s$ uses of $P$ satisfies
\[
                      \sigma s\ge n-m-(N-n).
\]
In particular, when $V=W^d$ for some $W\subseteq X$ of size $M$ the stronger bound $\sigma s\ge n-M$ holds.
\end{cor}
\begin{proof}
If a layer agrees with $\Gamma$ at $x$, then $x_{a+1}=f_a(x_a)$ for all $a$. The first coordinate determines all the others, so there are at most $m$ such tuples. At most $N-n$ points of $V$ rotate outside $V$. Even if the layer agrees on every one of these exceptional inputs, Lemma~\ref{delete} gives the stated bound. When $V=W^d$, rotation preserves $V$ and there are only $M$ choices for the first coordinate.
\end{proof}

With the natural coordinate encoding of a full $M\times M$ square, the witness is transposition of the array. A fixed exchange of two points must occur at least $M(M-1)/2$ times, even if singular layers are allowed. The encoding matters here. For odd $M$, let $\tau$ be an involution of $W$ with exactly one fixed point. The product $(i,j)\mapsto(i,\tau(j))$ and array transposition both have $M$ fixed points and $(M^2-M)/2$ two-cycles. They are conjugate, so a target-dependent relabelling would allow one layer with no interconnection.

\section{Constant alphabets}\label{constsec}

\begin{proof}[Proof of Theorem~\ref{constant}]
Since $n>m^{d-1}\ge m$, Proposition~\ref{onetransposition} provides a universal architecture whose interconnection is a single transposition, of support $2\le B$, with depth at most $9(n-1)+1=9n-8$. For the lower bound, Proposition~\ref{counting} applies to every permutation $P$, whatever its support, and gives depth at least $(n\log n-\log2)/(dm\log m)$. Since $n>m^{d-1}$ we have $\log n>(d-1)\log m$, hence
\[
 \frac{n\log n}{dm\log m}>\frac{(d-1)n}{dm}\ge\frac{n}{2m},
 \qquad
 \frac{\log 2}{dm\log m}\le\frac{\log2}{6\log3}<1 .
\]
This proves $\DepthOpt_d(n,m,B)\ge n/(2m)-1$.
\end{proof}

Over a constant alphabet the counting obstruction alone forces linear depth, and the cheapest interconnection, a single transposition, matches it up to the factor $18m$. Theorem~\ref{main} covers the opposite regime, where $d$ is fixed and $m$ grows.

When $m$ and $d$ grow together the available bounds do not match. Suppose $n\ge m^d/2$, $m\ge13$ and $B\ge2dm$. The proof of Proposition~\ref{instruction} uses only $n\le(m-1)m^{d-1}+1$, not $m=m_*$, so its bound applies at side $m$. Then $r=\lfloor(m-6)/7\rfloor$ in Section~\ref{compile}, so $m/r\le19$, and the costs of Lemmas~\ref{parity} and~\ref{line} satisfy $\Phi,\Psi=O(d)$ and $s_0=O(d^2)$; the bound~\eqref{upper} is therefore $O(d^2m^{d-1})$. On the other hand Theorem~\ref{constant} gives depth at least $m^{d-1}/4-1$, and depth at most $9n$. The two sides differ by a factor $O(\min\{m,d^2\})$. The factor $d^2$ has two sources: the $2d-1$ rounds of Lemma~\ref{routing}, each of which permutes the lines of one direction while a layer could update all $d$ coordinates at once, and the cost $a_0=18d+11$ of a single exchange in Lemma~\ref{parity}, which cancels the families of all $d$ directions. Removing either loss appears to require an interconnection that acts on many directions in one use.

\section{Consequences and limitations}\label{limits}

For two factors Theorem~\ref{cap} gives the minimum square side
$\ceil{(1+\sqrt{4n-3})/2}$ whenever this value is at least three. In general the exact obstruction is the loss of $m^{d-1}$ image points at the first singular layer. The reversible operations of Section~\ref{construction} use special symbols to specify a permutation but require no empty positions. This distinction allows the fast construction to attain the capacity bound exactly. The minimum refers to equal sides $m\ge3$. In particular, the argument using a third symbol to realize a transposition does not settle the binary case.

The trade-off has a direct interpretation in terms of storage. With explicit unary tables, a depth-$\ell$ program has $dm\ell$ entries, excluding the fixed interconnection. At the side of Theorem~\ref{main}, the optimal worst-case number of entries for fixed $d$ is
\[
       \Theta_d\big(n\max\{1,n^{1/d}/B\}\big).
\]
At the threshold $B=\Theta_d(n^{1/d})$ this is linear. A sparse list of the moved points and their images adds only $O_d(n^{1/d})$ tuples there. These estimates concern explicit tables. They make no claim about the shortest description of an individual map, or the time needed to find its shortest program.

The implied constants have not been optimized, and they are not small. By Lemma~\ref{parity} an exchange within a line costs at most $a_0=18d+11$ and an exchange of arbitrary points at most $s_0=(2d-1)a_0$, and both costs are multiplied by $m^{d-1}$ in~\eqref{upper}. Evaluating that bound at $d=2$ and the budget of Table~\ref{tab:sizes} gives a depth near $10^3\sqrt n$. Determining the optimal leading constant remains open.

Two changes of quantifiers deserve attention. First, if the encoding can be chosen for each target, the rank obstruction survives, whereas the counting argument no longer counts labelled targets correctly. Second, the finite bound~\eqref{upper} retains its dependence on $d$. For growing $d$ the passage from $n^{1/d}$ to an integer side can enlarge the state space by an unbounded factor. Even for a fixed alphabet the choice of allowed switches matters. A shuffle-exchange network~\cite{wf} can make independent decisions on different pairs, whereas a single binary coordinate in our model has only four unary maps. For alphabets of at least three symbols, Theorem~\ref{constant} determines the optimal depth for many small registers on nearly full grids up to a factor $18m$; the binary case, and the regime in which $m$ and $d$ grow together (Section~\ref{constsec}), remain open.

\section*{Acknowledgments}
The first author acknowledges support from the research project FoMaSE (Foundations for Macro programming-based Software Engineering, Grant No.~FIS-2024-00174, CUP J53C25002170001, funded by the Italian Ministry of University and Research (MUR) under the Italian Science Fund (FIS3) Starting Grant). This paper contributes to the FoMaSE research agenda.

\section*{Disclosure on AI Use}
OpenAI's ChatGPT and Anthropic's Claude were used to explore constructions, develop and check proofs, write and run computational tests, search the literature, and draft and revise the manuscript. The authors assume responsibility for all content.

\end{document}